\documentclass[12pt]{article}

\usepackage[margin=1in]{geometry}
\usepackage[utf8]{inputenc}
\usepackage{amsmath,amssymb,amsthm}
\usepackage{mathtools}
\usepackage{bm}
\usepackage{graphicx}
\usepackage{xcolor}
\usepackage[colorlinks=true, linkcolor=blue, citecolor=blue, urlcolor=blue, hypertexnames=false]{hyperref}
\hypersetup{pdftitle={A honeycomb with rotating disks that approaches its constituent's full shear modulus at zero bulk modulus}, pdfauthor={Chun-Teh Chen}}
\usepackage[numbers]{natbib}
\usepackage{microtype}
\usepackage{booktabs}
\usepackage{caption}
\usepackage{float}

\newcommand{\dev}{\operatorname{dev}}
\newcommand{\tr}{\operatorname{tr}}
\newcommand{\dvg}{\operatorname{div}}

\newtheoremstyle{result}{\topsep}{\topsep}{\normalfont}{}{\bfseries}{.}{ }{\thmname{#1}\thmnumber{ #2}\thmnote{ (#3)}}
\theoremstyle{result}
\newtheorem{result}{Result}

\graphicspath{{./}{figures/}}
\allowdisplaybreaks

\title{\textbf{A honeycomb with rotating disks that approaches its constituent's full shear modulus at zero bulk modulus}}

\author{Chun-Teh Chen}

\date{
  \small Department of Materials Science and Engineering, University of California,\\
  \small Berkeley, CA, USA\\[4pt]
  \small Correspondence: \texttt{chunteh@berkeley.edu}}

\begin{document}

\maketitle

\begin{abstract}
We describe a family of honeycombs composed of one incompressible linear elastic solid and void.
Their effective bulk modulus tends to zero, while their shear modulus approaches that of the solid.
A row of solid disks sits in the narrow gap between neighboring hexagonal blocks, with many thin plates connecting each disk to both blocks and to its neighboring disks.
The plates attached to a block point toward a single point inside the disk, the pivot for that block, and the two pivots in each disk are separated by a small distance.
As the honeycomb expands, the disks rotate, and the plates only bend, remaining unchanged in length to first order.
Under shear, the plates carry axial forces, while the small moments remaining on the disks are transmitted along each face via the plates between the disks and cancel at the junctions of three blocks.
One integer, the number of disks on each face, determines all dimensions.
We derive upper bounds on the bulk modulus and on the loss in shear modulus, both inversely proportional to this number.
With 100 disks on each face, the bulk modulus is below 5\% of the constituent's shear modulus.
Finite-element analysis for this honeycomb yields about 3.5\% of the constituent's shear modulus for the bulk modulus and about 95\% for the shear modulus.
Rotating the plates at the junctions by a small angle increases the bulk modulus, while narrowing the groups of plates at the junctions and between the blocks and the disks reduces the shear modulus.
In finite-element analysis, these two changes yield a wide range of bulk and shear moduli.
\end{abstract}

\section{Introduction}\label{sec:intro}

Materials that expand or contract freely while resisting changes in shape have a low bulk modulus and a high shear modulus.
Their Poisson's ratio is close to the lower limit of $-1$ \citep{Greaves2011}.
These materials are called dilational \citep{Milton1992,Buckmann2014} and are the extreme case of auxetic materials, which widen when stretched \citep{Evans1991}.
Auxetic materials expand through different mechanisms.
In a re-entrant foam, the ribs point inward, and tension pulls them outward \citep{Lakes1987}.
In a network of rigid squares hinged at their corners, the squares rotate \citep{Grima2000}.
In a chiral honeycomb, circular nodes rotate, and the ligaments connecting them bend \citep{Prall1997}.
Structures with ideal hinges can have zero bulk modulus yet still resist shear \citep{Sun2012,Milton2013,Acuna2022}.
In solid--void mixtures, however, mechanisms that enable free dilation often reduce resistance to shear \citep{Milton2021}.

With sufficiently stiff and sufficiently compliant constituents, any positive-definite elasticity tensor can be realized \citep{Milton1995}.
For a given solid and void, the possible effective tensors were partially characterized in 2017 \citep{Milton2017}.
In 2021, \citet{Milton2021} asked how large the effective shear modulus $\mu^{*}$ of an isotropic two-dimensional mixture of void and one incompressible linear elastic solid with shear modulus $\mu$ can be when its effective bulk modulus $\kappa^{*}$ is zero.
The effective shear modulus cannot exceed $\mu$ \citep{Hill1963}.
Milton's own construction \citep{Milton2021}, an isotropic polycrystal \citep{Avellaneda1996,Milton2021planar} of a layered material, reaches $4\mu/5$ in the limit.
In 2026, a honeycomb with sliding interfaces demonstrated that the normalized shear modulus $\mu^{*}/\mu$ can exceed 0.8528 \citep{Chen2026}.
Bogdan \citep{Bogdan2026,Bogdan2026b} later reported that the supremum $S$ of $\mu^{*}/\mu$, as defined in \citep{Chen2026}, is exactly 1, and that every pair of moduli with $0\le\kappa^{*}<\infty$ and $0<\mu^{*}<\mu$ can be achieved, with a cell constructed for each pair.

In this work, we describe a different honeycomb that approaches the same limit.
A row of small solid disks sits in every gap between its hexagonal blocks, and many thin plates connect the disks to the blocks and to one another.
The motion of the disks separates the two moduli.
When the honeycomb expands, all disks rotate, the plates only bend, and the gaps open with little resistance.
In shear, the disks are held against rotation, and each gap acts like a thin layer of glue between two blocks.
This glue is softer than the solid.
With more disks on each face, however, it becomes thinner but hardly softer, so the shear modulus approaches that of the solid.

This work presents the geometry, the dilational mechanism, and the shear load path.
The honeycomb has one solid hexagon per period, and all dimensions are explicitly specified.
One integer $M$, the number of disks on each face of a hexagon, determines all of them.
For finite $M$, the plates still resist bending, leaving a small bulk modulus, and the glue still has a thickness, which reduces the shear modulus.
For each modulus, we first explain the mechanism and then derive a bound for finite $M$, from above for $\kappa^{*}$ and from below for $\mu^{*}$.
Together, the two bounds yield $\kappa^{*}\to0$ and $\mu^{*}\to\mu$ as $M\to\infty$, and therefore $S=1$.
Finite-element analysis (FEA) provides both moduli of this honeycomb for $M$ up to 100.
Finally, FEA shows that the same arrangement of blocks, disks, and plates can have a wide range of other bulk and shear moduli.
The angle of the plates at the junctions primarily controls the bulk modulus, and the widths of the groups of plates primarily control the shear modulus.

The honeycomb builds on two earlier ideas.
The idea of tying small bodies along each face and balancing their load at the block junctions comes from the frames of Bogdan \citep{Bogdan2026,Bogdan2026b}.
In shear, the blocks leave a load on each body.
This load is transmitted along the face and balanced at the junctions, given that the mean stress is trace-free.
Numerous thin plates connect these bodies to the blocks; they bend easily yet retain their capacity to transmit axial force.
This second idea comes from the honeycomb with sliding interfaces \citep{Chen2026}.
Earlier designs also join solid blocks with rows of thin, parallel plates \citep{Sigmund2000,Ostanin2018,Bacigalupo2020}.
In Bogdan's planar frames, the bodies are collars that translate as the frame expands, and the load transmitted along each face is a force.
Here, the bodies are disks that rotate, and this load is a moment.

\section{Results}\label{sec:results}

\subsection{The honeycomb with rotating disks}\label{sec:2.1}

\begin{figure}[t]
  \centering
  \includegraphics[width=\textwidth]{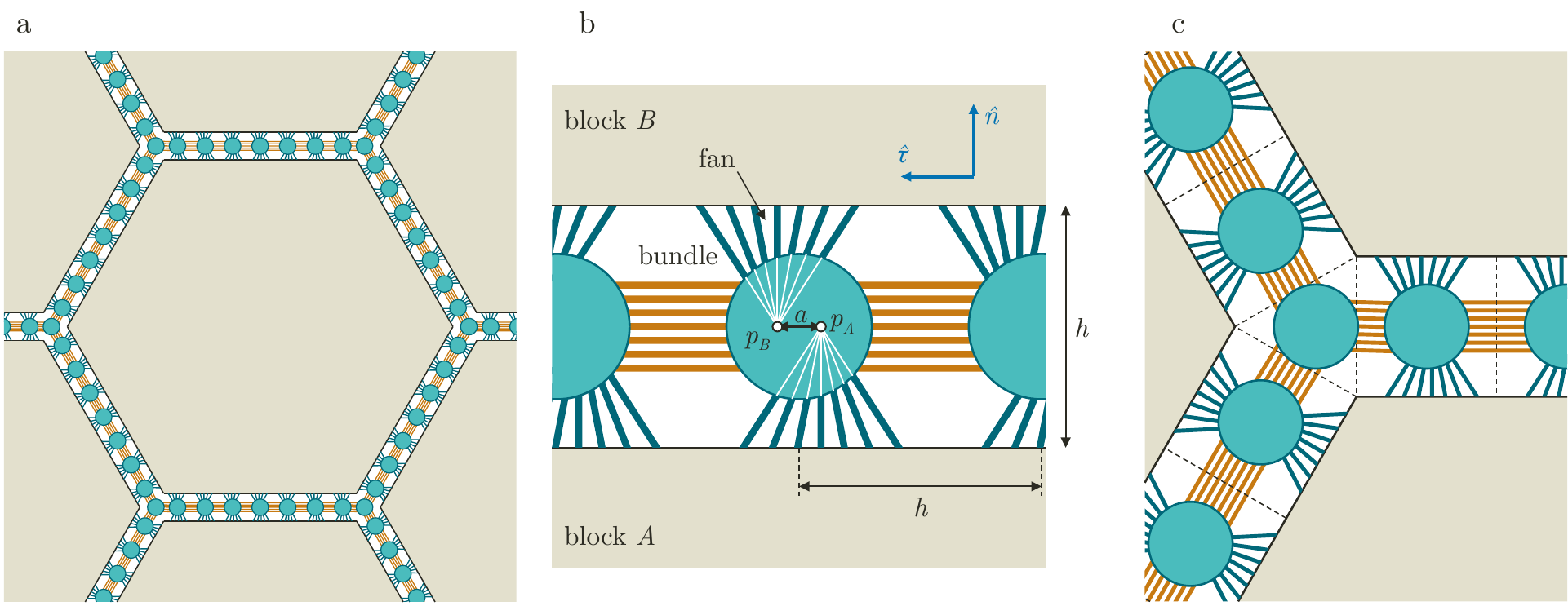}
  \caption{\textbf{The honeycomb with rotating disks.} (a) Regular hexagonal blocks (beige) with a row of solid disks (teal) in every gap, illustrated at $M=7$. (b) One disk between the blocks $A$ and $B$. Fans of plates (dark teal) connect the disk to the blocks, and bundles of plates (orange) connect it to its neighbors. The center lines of the plates in a fan meet at the pivot for that block, $p_{A}$ or $p_{B}$. (c) Enlargement of a three-block junction, with one more disk at its center. The dashed lines divide the gaps into squares and equilateral triangles of edge length $h$. The drawings are schematic: they show only a few of the $M^{2}$ plates in each fan and bundle, and the distance $a$ between the two pivots is exaggerated in (b).}
  \label{fig:1}
\end{figure}

We consider a periodic honeycomb of regular hexagonal blocks with a row of small disks in every gap between them (Fig.~\ref{fig:1}).
The blocks and disks are made from the same incompressible solid with shear modulus $\mu$.
Thin plates of the same solid, separated by void, connect the disks to the blocks and to one another.
The plate directions determine which motions are free and which forces can be transmitted.

A fan of plates connects a disk to a block (Fig.~\ref{fig:1}b).
The center lines of these plates meet at one point inside the disk, the pivot for that block.
A fan acts like a hinge: the disk can rotate about the pivot while the plates only bend.
Any displacement of the pivot relative to the block stretches or compresses some plates, since they point in different directions.
Flexural pivots, which replace bearings in precision mechanisms, work in the same way for small motions \citep{Wittrick1951,Pei2008}.
A bundle of parallel plates connects two neighboring disks.
These plates only bend when the two disks translate relative to one another in a direction transverse to the plates; any relative rotation or axial displacement of the disks, however, stretches or compresses some of them.

One integer $M$, the number of disks on each face, determines all dimensions.
All lengths are divided by the center spacing $d$, the distance between the centers of neighboring blocks, making them dimensionless.

\textbf{Blocks.} The blocks have edge length $Mh$, and their centers form a triangular lattice.
Neighboring blocks have parallel faces at a normal separation $h$.
In units of $d$, the center spacing is $\sqrt{3}Mh+h=1$, which yields
\begin{equation}\label{eq:1}
  h=\frac{1}{\sqrt{3}M+1}.
\end{equation}
The gaps between the blocks consist of squares, $M$ along each face, and equilateral triangles, one at each junction of three blocks.
All the squares and triangles have edge length $h$ (Fig.~\ref{fig:1}c).

\textbf{Disks.} A solid disk of radius $0.3h$ sits at the center of every square and of every triangle.
Each face has a row of $M$ disks with pitch $h$, and each junction has one more disk.

\textbf{Pivots.} Each disk has one pivot for every block beside it, two on a face and three at a junction.
The pivot is the point about which the disk rotates relative to that block when the honeycomb expands.
It lies inside the disk, close to its center $O$.
The disks need not be circular; only the positions of the pivots matter for the mechanism.
The results below are for circular disks.

Consider first a disk on a face, between two blocks $A$ and $B$ with centers $c_{A}$ and $c_{B}$ (Fig.~\ref{fig:1}b).
The unit vector $\hat{n}=c_{B}-c_{A}$ points from $A$ to $B$, and $\hat{\tau}=J\hat{n}$ points along the gap, where $J$ rotates a vector counterclockwise by $90^{\circ}$.
The two pivots lie on the center line of the gap, at a distance $a/2$ to either side of $O$:
\begin{equation}\label{eq:2}
  p_{A}=O-\frac{a}{2}\,\hat{\tau},\qquad p_{B}=O+\frac{a}{2}\,\hat{\tau},\qquad a=h^{2}.
\end{equation}
Here, $a$ and $h$ are in units of $d$; with $d$ written out, $a=h^{2}/d$.

At a junction, the disk has three pivots around $O$, one for each block.
The pivot for a block $B$ is $p_{B}=O+aJ(c_{B}-O)$, where the three pivots are $120^{\circ}$ apart.
For any two blocks $A$ and $B$ beside the same disk, on a face or at a junction,
\begin{equation}\label{eq:3}
  p_{B}-p_{A}=aJ(c_{B}-c_{A}).
\end{equation}
Any two pivots of a disk are a distance $a$ apart.

\textbf{Fans.} A fan of $n=M^{2}$ plates connects each disk on a face to each of its two blocks.
The center lines of the plates pass through the pivot for that block and make the angles $\beta(2j-1-n)/n$, $j=1,\ldots,n$, with the normal of the face, where $\beta=2/3$ rad.
The plates spread evenly over about $38^{\circ}$ on either side of the normal.
The disks at the junctions have no fans.

\textbf{Bundles.} A bundle of $n$ parallel plates connects any two neighboring disks.
The plates are parallel to the line through the pivots of the two disks for a common block, so they only bend when the honeycomb expands.
By \eqref{eq:3}, both common blocks yield the same direction.
On a face, all pivots lie on the center line of the gap, so the plates run along the gap.
At a junction, the pivots of the junction disk lie slightly to the side of this line, so the plates are tilted by a small angle of less than $2^{\circ}$ relative to the line through the centers of the two disks.
In both cases, the center lines lie at the signed distances $y_{j}=0.2h(2j-1-n)/n$, $j=1,\ldots,n$, from the parallel line through the midpoint between the two disks.

\textbf{Plates.} Every plate is straight, has the width $t=h/(5n)$, and ends where it meets the two bodies it connects.
The plates of a fan or a bundle have the total width $nt=0.2h$ regardless of $M$.
Relative to the pitch, increasing $M$ divides the same total width into more and thinner plates.

\textbf{Clearances.} We take $M\ge7$, which gives $h\le0.08$ and $a\le0.08h$.
The pivots of a disk are close enough that no two plates touch.
In a fan, the extended edges of neighboring plates meet about $0.15h$ from the pivot, which is inside the disk.
In a bundle, the center lines of neighboring plates are $2t$ apart.
Outside the disks, the bundles stay within $0.212h$ of the center line of the gap, and the fans stay outside this range.
A fan meets the face within $0.44h$ of the middle of its pitch, so it touches neither the next fan nor the disk at a junction, which reaches less than $0.012h$ into the last square.
At a junction, the directions to the three neighboring disks are $120^{\circ}$ apart, and outside the disk, each bundle stays within $45^{\circ}$ of its direction.
The disk and the plates fill less than half of each square, so the voids occupy an area fraction of order $h$.

One periodic cell contains one block, $3M+2$ disks, and $(9M+3)n$ plates.
The honeycomb has sixfold symmetry about every block center, so its effective elasticity tensor is isotropic \citep{Christensen1987}.

\subsection{The dilational mechanism}\label{sec:2.2}

\begin{figure}[t]
  \centering
  \includegraphics[width=\textwidth]{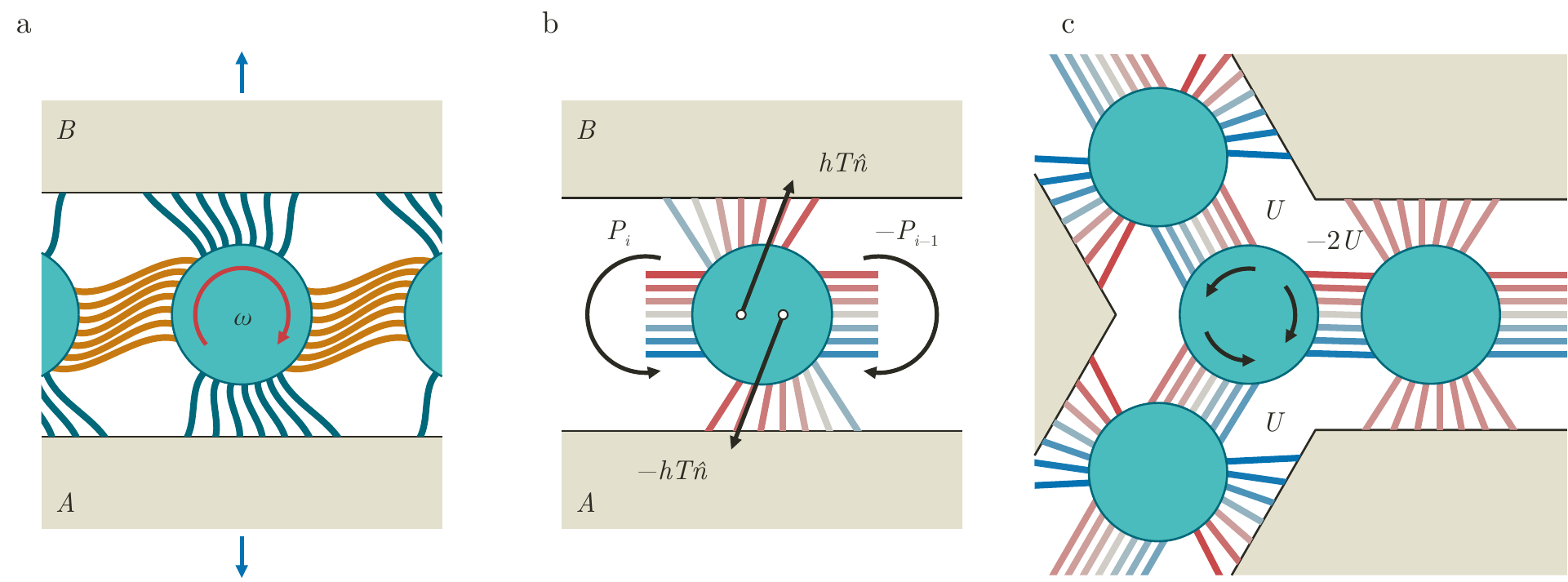}
  \caption{\textbf{Dilation and shear.} (a) Schematic of the infinitesimal dilational mechanism: the blocks move apart (blue arrows), all disks rotate by the same amount $\omega$ (red arrow), and the plates only bend. The displacements are exaggerated. (b) Forces and moments on disk $i$ of a face in shear, drawn for $N>0$ and $i>M/2+1$, with the symbols in Section~\ref{sec:2.3}. The fans transmit the forces $hT\hat{n}$ and $-hT\hat{n}$, which act at the two pivots (white dots). The bundles hold the disk against rotation with the moments $P_{i}$ and $-P_{i-1}$. Red plates are in tension, and blue plates are in compression. (c) A three-block junction under a deviatoric stress whose largest tension is normal to the faces of the horizontal gap. The three gaps exert the moments $-2U$, $U$, and $U$ on the disk at the junction, which add up to zero. Here, $U=MahN/4$, where $N$ is the normal traction on the faces of the horizontal gap. The drawings are schematic, as in Fig.~\ref{fig:1}.}
  \label{fig:2}
\end{figure}

When the honeycomb expands, the blocks move apart, all disks rotate together, and the plates bend without stretching.
To demonstrate this mechanism, we keep the blocks and disks rigid and move each block center $c_{B}$ by the infinitesimal displacement $ec_{B}$ without rotating the block, so the macroscopic strain is $eI$.
Two neighboring blocks then move apart by $e$.
The disk between them is hinged to both blocks at its two pivots, and each pivot moves with its respective block.
The two pivots are a distance $a$ apart along the gap, and they are displaced by $e$ relative to each other across it, so the disk must rotate by the angle $e/a$, in radians (Fig.~\ref{fig:2}a).
With the same infinitesimal rotation $\omega$ for every disk, the displacement of a point $X$ in a disk is
\begin{equation}\label{eq:4}
  u(X)=e\,c_{B}+\omega J(X-p_{B}),\qquad \omega=-\frac{e}{a},
\end{equation}
where $B$ is a block beside the disk.
By \eqref{eq:3}, all blocks beside the disk yield the same displacement, because $J^{2}=-I$.
Relative to each of these blocks, the disk rotates clockwise by $e/a$ about the pivot for that block.

The center line of every plate in a fan passes through the pivot.
Relative to the block, the end of the plate at the disk moves transversely to the plate.
All disks rotate by the same amount, so neighboring disks translate relative to each other.
The disks at the junctions have no fans; we give them the same rotation as their neighbors, because the bundles resist any relative rotation.
Let $p$ and $p'$ be the pivots of two neighboring disks for the same block.
The displacements \eqref{eq:4} of these disks differ by $\frac{e}{a}J(p'-p)$ at every point.
This difference is transverse to the plates of the bundle, which are parallel to $p'-p$.
In this mechanism, the center lines of all plates keep their length to first order, and the plates only bend.

Therefore, the honeycomb resists dilation only through the bending stiffness of its plates, which varies with the cube of their width, as in honeycombs whose walls bend \citep{Gibson1982}.
Dividing a plate of width $nt$ into $n$ plates reduces the bending stiffness by a factor of $n^{2}$ and leaves the axial stiffness unchanged.
For this reason, the honeycomb is composed of numerous thin plates.

\textbf{The bulk modulus for finite $M$.} To bound the bulk modulus, we use the definition of the effective moduli by the minimum energy of a periodic cell \citep{Chen2026,Milton2002}.
For every symmetric macroscopic strain $E$,
\begin{equation}\label{eq:5}
  \kappa^{*}(\tr E)^{2}+2\mu^{*}|\dev E|^{2}=\min_{u}\frac{2}{\sqrt{3}}\int2\mu\,|\epsilon(u)|^{2}\,dX,
\end{equation}
where $\epsilon(u)$ is the strain of the displacement $u$, and $\dev E=E-(\tr E)I/2$ is the deviatoric part of $E$.
The integral covers the solid within a single periodic cell, and $\sqrt{3}/2$ is the area of the cell.
The minimum is taken over all displacement fields of the form $u(X)=EX+\tilde{u}(X)$, with $\tilde{u}$ periodic, that preserve the volume of the solid, $\dvg u=0$.
The energy of any such field is at least as large as the left-hand side.

In each plate, let $s$ run along the center line and $y$ across it.
The bodies at the two ends of a plate move rigidly.
The two ends of the plate have the same displacement along its center line.
After a common translation is subtracted, the displacement of each body has the form $(-yw',w)$, where $w$ is linear in $s$, and its slope $w'$ is the rotation of the body.
A prime denotes a derivative with respect to $s$.
As in \citep{Chen2026}, we join these two rigid motions by the bending field
\begin{equation}\label{eq:6}
  u=\Bigl(-yw',\;w+\frac{y^{2}w''}{2}\Bigr),
\end{equation}
where $w(s)$ is now the polynomial of degree 5 that has the values and slopes of these linear functions at the two ends and $w''=0$ there.
The field is exactly incompressible, and its strain yields
\begin{equation}\label{eq:7}
  \int_{-t/2}^{t/2}|\epsilon(u)|^{2}\,dy=\frac{t^{3}}{6}\,w''^{2}+\frac{t^{5}}{640}\,w'''^{2}.
\end{equation}
The first term is the bending energy of a thin beam, and the second term is a shear energy, which is much smaller when integrated along the plate.
To obtain the bound, we integrate \eqref{eq:7} along the plate.
Because a plate ends at the curved rim of a disk, we apply \eqref{eq:6} between two full cross-sections close to the bodies, and the short pieces beyond them move with the bodies.
Keeping the short pieces rigid can only increase the energy, so the result remains an upper bound.
In a fan plate, these cross-sections are $0.345h$ and $0.495h$ from the pivot; in a bundle plate, they are $0.31h$ and $0.46h$ from the center of one disk, measured along the plate.
The part that bends is $0.15h$ long for every $M$.
At these two cross-sections, $|w|\le|e|h/a$ and $|w'|\le|e|/a$ because each disk rotates by $|e|/a$ about a pivot that is less than $h$ away.
To show that $\kappa^{*}$ approaches zero as $M$ increases, we collect all numerical factors in a constant $C$, which does not depend on $M$ or $e$ and may differ from line to line.
The energy of one plate is at most $C\mu e^{2}t^{3}/(a^{2}h)$, and a periodic cell contains at most $Cn/h$ plates of width $t=h/(5n)$.
With $a=h^{2}$ and $n=M^{2}$, summation yields
\begin{equation}\label{eq:8}
  \frac{\kappa^{*}}{\mu}\le\frac{Ch}{a^{2}n^{2}}\le Ch.
\end{equation}

\begin{result}[the bulk modulus approaches zero]\label{res:1}
For every $M\ge7$, the honeycomb satisfies $0\le\kappa^{*}/\mu\le Ch$, where $C$ is independent of $M$.
Because $h=1/(\sqrt{3}M+1)$, $\kappa^{*}/\mu$ approaches zero as $M$ increases.
For $M=100$, $\kappa^{*}/\mu<0.050$.
\end{result}
\noindent The numerical bound for $M=100$ does not use the constant $C$.
To obtain it, we calculate the length of each plate between its two outermost full cross-sections from the geometry and sum the energy \eqref{eq:7} of the field \eqref{eq:6} over all plates of a periodic cell.
This bound requires no FEA.

\subsection{The load path in shear}\label{sec:2.3}

In shear, the honeycomb holds its disks against rotation, with each gap acting as a thin layer of glue between two blocks.
We first explain what holds the disks against rotation and why the gaps then act like glue.

\textbf{What holds the disks.} We apply a macroscopic shear strain to the honeycomb while keeping it from rotating.
The key point is that the disks at the junctions do not rotate, and symmetry alone proves this.
Let $\omega$ be the rotation of such a disk, averaged over its area.
The honeycomb does not change under a rotation through $120^{\circ}$ about the center of the disk, so rotating the shear strain through $120^{\circ}$ does not change $\omega$.
A shear strain and its copies rotated by $120^{\circ}$ and $240^{\circ}$ add up to zero.
By superposition, $3\omega=0$, so the disk does not rotate.
This holds for every $M$ and assumes nothing about the other disks.
The blocks do not rotate for the same reason.
In dilation, the three rotated strains are identical and do not cancel, so the disk can rotate.

In shear, each row of disks along a face is held at both ends.
The bundles resist relative rotation between neighboring disks, so the disks between the junctions rotate only as far as the bundles deform.
For large $M$, this rotation is far smaller than in dilation, as we estimate below.

\textbf{The gaps act like glue.} The plates of a fan point in different directions, so a fan can transmit a force in any direction through its pivot.
If only its two fans acted on a disk, however, the disk would function as a short link between two hinges.
It would transmit a force only along the line passing through its two pivots, that is, along the gap.
The blocks could then move apart with little resistance, as they do in dilation.
A disk that is held against rotation transmits a force in any direction between blocks.
The gap then carries both the normal and shear components of the traction, like a layer of glue.
Models of bonded joints represent such a thin, soft layer with springs that resist both opening and sliding \citep{Goland1944,Geymonat1999}.
In the honeycomb with sliding interfaces \citep{Chen2026}, the plates between two blocks are parallel, so in the limit of thin plates, each interface transmits a force only along its plates.

The glue is softer than the solid because the plates fill only part of the gap.
However, for every $M$, the plates of a fan spread over the same angles, and their total width is the same share of the pitch.
As $M$ increases, the glue becomes thinner but hardly softer.
The gaps then contribute less and less to the macroscopic strain, and in shear, the honeycomb behaves more and more like the full solid.
In dilation, the same glue lets go because all disks can rotate together.

\textbf{The shear modulus for finite $M$.} We follow the forces from block to block and build a trial stress for the honeycomb.
Let $T$ be a deviatoric stress with $|T|^{2}=T:T=1$.
In the trial stress, every block carries $T$ and a small additional stress.

\textbf{Traction on a face.} Consider the gap between two blocks $A$ and $B$, with the unit vectors $\hat{n}$ and $\hat{\tau}$ as in Fig.~\ref{fig:1}b.
The stress $T$ exerts the traction $T\hat{n}=N\hat{n}+G\hat{\tau}$ on a face, with the normal component $N$ and the shear component $G$.
The normals of the three pairs of faces are $60^{\circ}$ apart, and $T$ is deviatoric.
Therefore, $|T\hat{n}|^{2}=1/2$ on every face, and
\begin{equation}\label{eq:9}
  \sum N=\sum G=0
\end{equation}
over the three directions of the faces.

\textbf{Forces in the fans.} Each fan transmits the force that $T$ exerts on one pitch of the face.
The fan to $B$ pulls the disk with the force $hT\hat{n}$, and the fan to $A$ pulls it with $-hT\hat{n}$ (Fig.~\ref{fig:2}b).
The plates of a fan spread over about $38^{\circ}$ on either side of the normal, so their axial forces can carry both components of the traction.

\textbf{Moment on a disk.} The two forces act at the pivots $p_{B}$ and $p_{A}$, which are a distance $a$ apart along the gap.
They generate the moment $a\hat{\tau}\times hT\hat{n}=-ahN$ on the disk, taking counterclockwise as positive.
The shear component $G$ does not contribute to the moment because it acts parallel to the line through the two pivots.
The bundles hold the disk against this moment.

\textbf{Moments in the bundles.} The bundles transmit the moments of all disks along the face.
We number the disks of the gap from 1 to $M$ in the direction of $\hat{\tau}$ and the disks at the two junctions 0 and $M+1$.
For $i=0,1,\ldots,M$, the bundle between the disks $i$ and $i+1$ exerts the moment
\begin{equation}\label{eq:10}
  P_{i}=\Bigl(i-\frac{M}{2}\Bigr)ahN
\end{equation}
on disk $i$ and $-P_{i}$ on disk $i+1$.
Every disk on the face is in equilibrium because $P_{i}-P_{i-1}-ahN=0$.
The row of disks acts like a beam whose bending moment changes by $ahN$ at every disk.
The honeycomb and $T$ do not change under a rotation through $180^{\circ}$ about the middle of the gap.
We choose the same moment, $-(M/2)ahN$, on the disks at the two junctions.
As in a beam, the plates on one side of a bundle are in tension, while those on the other side are in compression, and their axial forces are proportional to $y_{j}$.

These moments also show how far the disks along a face rotate.
For this estimate only, we treat the disks as rigid and the plates as axial springs.
The moment in \eqref{eq:10} is at most of order $a$, and the width of a bundle is of order $h$.
The axial stress in its plates is at most of order $a/h^{2}=1$ and does not grow with $M$.
Neighboring disks rotate relative to each other by an angle of the order of the macroscopic strain or less.
Along a face, these angles add up to at most order $1/h$ times the strain, whereas in dilation, every disk rotates by $1/a=1/h^{2}$ times the strain.
The rotation in shear opens the gap by at most order $a/h=h$ times the strain.
It makes the glue somewhat softer but does not release it.

\textbf{Moments at a junction.} The disk at a junction receives the moment $-\frac{M}{2}ahN$ from each of its three gaps through the bundles.
By \eqref{eq:9}, the three moments add up to zero,
\begin{equation}\label{eq:11}
  -\frac{M}{2}\,ah\,(N_{1}+N_{2}+N_{3})=0,
\end{equation}
where $N_{1}$, $N_{2}$, and $N_{3}$ are the normal components of the traction in the three gaps (Fig.~\ref{fig:2}c).
The sum of the moments is zero because $T$ is deviatoric.
Under hydrostatic stress, all three moments are equal, so they cannot cancel one another.
This load path is therefore unavailable, and the honeycomb can expand through the mechanism described in Section~\ref{sec:2.2}.
Consequently, the honeycomb is stiff in shear and soft in dilation.

\textbf{From the stress to the shear modulus.} Let $\sigma$ be the trial stress in the blocks, disks, and plates, extended by zero into the void.
In equilibrium, its mean over a periodic cell equals the sum of the forces between the bodies times the vectors between their centers, divided by the area of the cell.
The bundles transmit moments but no resultant force, so they do not contribute to the mean stress.
Through its fans, each of the three gaps of a cell transmits the force $MhT\hat{n}$ between two blocks whose centers are $\hat{n}$ apart, and $\sum\hat{n}\otimes\hat{n}=\frac{3}{2}I$ over these gaps.
By \eqref{eq:1}, the mean stress is
\begin{equation}\label{eq:12}
  \frac{2}{\sqrt{3}}\sum MhT\hat{n}\otimes\hat{n}=\sqrt{3}Mh\,T=(1-h)T.
\end{equation}
By the complementary energy principle, any equilibrium stress field provides a lower bound for the shear modulus.
Therefore, determining the actual stress in the honeycomb is unnecessary.
The mean stress in \eqref{eq:12} is deviatoric, so $\kappa^{*}$ does not enter, and the principle yields, as in \citep{Chen2026},
\begin{equation}\label{eq:13}
  \frac{\mu^{*}}{\mu}\ge\frac{\frac{\sqrt{3}}{2}(1-h)^{2}}{\int|\dev\sigma|^{2}\,dX}.
\end{equation}
The integral covers the solid in one periodic cell and splits into two parts.
The uniform stress $T$ in the block contributes $\frac{\sqrt{3}}{2}(1-h)^{2}$, the same as the numerator.
The stresses in the disks and plates and the additional stress in the block contribute the rest.
If the rest is small, the bound is close to 1.
In the limit, the shear modulus does not depend on the interface details.
It is enough that each pitch of a gap transmits both components of the traction and that the stresses in its parts do not grow as $h$ decreases.

Thin glue contributes little to this integral: on average, the stresses in the plates and disks do not grow with $M$, and these parts occupy an area of order $h$.
In the blocks, the plates exert concentrated tractions instead of the uniform traction $T\hat{n}$.
On each pitch, the difference between the two tractions has no net force and only a small moment, so the additional stress is small on average.
Appendix~\ref{sec:B} shows that all these contributions together add at most $Ch$ to the integral in \eqref{eq:13}.

\begin{result}[the shear modulus approaches that of the solid]\label{res:2}
For every $M\ge7$, the honeycomb satisfies $1-Ch\le\mu^{*}/\mu\le1$, where $C$ is independent of $M$.
\end{result}
\noindent The upper bound holds for any mixture of the solid and void \citep{Hill1963}: with the displacement $u(X)=TX$ of a uniform strain in \eqref{eq:5}, the mixture stores at most the energy of the full solid.
Results~\ref{res:1} and \ref{res:2} together yield $\kappa^{*}\to0$ and $\mu^{*}\to\mu$ as $M\to\infty$.
The supremum $S$ in \citep{Chen2026} includes such limits, so $S=1$.

\textbf{Choice of $a$ and $n$.} A larger distance $a$ reduces the rotation of the disks in dilation but increases the moments that the bundles transmit in shear.
More plates reduce the bending energy and do not affect the shear bound.
The same derivation holds for any distance $0<a\le0.08h$ and any number $n\ge2$ of plates.
It yields the first bound in \eqref{eq:8}.
The stresses in the bundles are of order $a/h^{2}$, which yields $1-\mu^{*}/\mu\le C(h+a^{2}/h^{3})$.
We choose $a=h^{2}$ and $n=M^{2}$ so that both bounds are of order $h$.
Apart from constant factors, these are the largest distance and the smallest number of plates for which this holds.

\subsection{Finite-element values and size}\label{sec:2.4}

Table~\ref{tab:1} lists the moduli of five honeycombs.
We compute them with Gmsh \citep{Geuzaine2009} and FEniCS \citep{Logg2012}, using quadratic triangles and a separate mesh in every plate.
Each plate interacts with the rest of the honeycomb only through its two ends.
To simulate a periodic cell with nine million plates, we first compute the stiffness of each plate with respect to its ends through static condensation \citep{Wilson1974} and use only this stiffness in the global system.
The calculations use a compressible solid, and we convert the computed moduli to those for the incompressible solid with the exact Cherkaev--Lurie--Milton compliance transformation \citep{Cherkaev1992}.
Each honeycomb is solved on three meshes, and the values are extrapolated with respect to mesh size.
For the values in Table~\ref{tab:1}, the last refinement changes $\kappa^{*}$ by at most 0.14\% and $\mu^{*}$ by at most 0.01\%.

\begin{table}[!ht]
  \centering
  \caption{Normalized moduli of five honeycombs. The bound is the upper bound derived in Section~\ref{sec:2.2}, rounded up. The last two columns are finite-element values.}
  \label{tab:1}
  \begin{tabular}{@{}rrccc@{}}
    \toprule
    $M$ & Plates per cell & Bound on $\kappa^{*}/\mu$ & $\kappa^{*}/\mu$ & $\mu^{*}/\mu$ \\
    \midrule
    8 & 4,800 & 0.898 & 0.56 & 0.641 \\
    16 & 37,632 & 0.369 & 0.252 & 0.774 \\
    32 & 297,984 & 0.167 & 0.116 & 0.867 \\
    64 & 2,371,584 & 0.079 & 0.055 & 0.926 \\
    100 & 9,030,000 & 0.050 & 0.035 & 0.950 \\
    \bottomrule
  \end{tabular}
\end{table}

As $M$ increases from 8 to 100, $\kappa^{*}/\mu$ decreases from 0.56 to 0.035, and $\mu^{*}/\mu$ increases from 0.641 to 0.950.
The bulk modulus and the loss in shear modulus both decrease roughly in proportion to $h$, in agreement with the bounds in Sections~\ref{sec:2.2} and~\ref{sec:2.3}.

In dilation, the plates bend like beams clamped at both ends.
For $M=100$, the bending energy of such beams yields the estimate $\kappa^{*}/\mu\approx0.0346$, which agrees with the finite-element value.
The bound is 1.4 times this estimate because the field \eqref{eq:6} has no curvature at the ends of a plate, where a clamped beam bends the most.

For $M=100$, \eqref{eq:1} and \eqref{eq:2} yield $h=0.0057$ and $a=3.3\times10^{-5}$ in units of the center spacing $d$.
With $d=10$ mm, the pitch is 57 \textmu{}m, the disks have a radius of 17 \textmu{}m, and any two pivots of a disk are 0.33 \textmu{}m apart.
The plates are 1.1 nm wide, only a few atoms across, so this honeycomb is a theoretical design at this scale.
The solid occupies 99.4\% of the area.

\subsection{Other bulk and shear moduli}\label{sec:2.5}

The honeycomb in Section~\ref{sec:2.1} is soft in dilation and stiff in shear.
The same arrangement of blocks, disks, and plates can also have very different bulk and shear moduli.
Only two design variables need to change: the angle $\alpha$ of the bundles at the junctions, and the width factor $\lambda$, which narrows the fans and these bundles together.

\textbf{Two load paths at a junction.} The disk at a junction is connected to only three bundles, so the loads they transmit must balance on it.
We neglect the small bending resistance of the plates, so each bundle exerts only a force along its plates and a moment about the center of this disk.
We count tension as positive.
Three axial forces $120^{\circ}$ apart balance on the disk only when they are equal, whereas three moments balance only when their sum is zero.
In dilation, symmetry makes the loads of the three bundles equal.
Equal forces balance, but equal moments do not, so the bundles transmit only forces.
In shear, the superposition argument in Section~\ref{sec:2.3} shows that the three forces add up to zero, and so do the three moments.
Moments that add up to zero balance, but equal forces that add up to zero must vanish, so the bundles transmit only moments.
For given forces in its plates, the moment that a bundle transmits does not depend on their direction.
The angle of the bundles can increase the bulk modulus with little effect on the shear modulus, which is controlled mainly by the widths of the bundles and fans.

\begin{figure}[t]
  \centering
  \includegraphics[width=\textwidth]{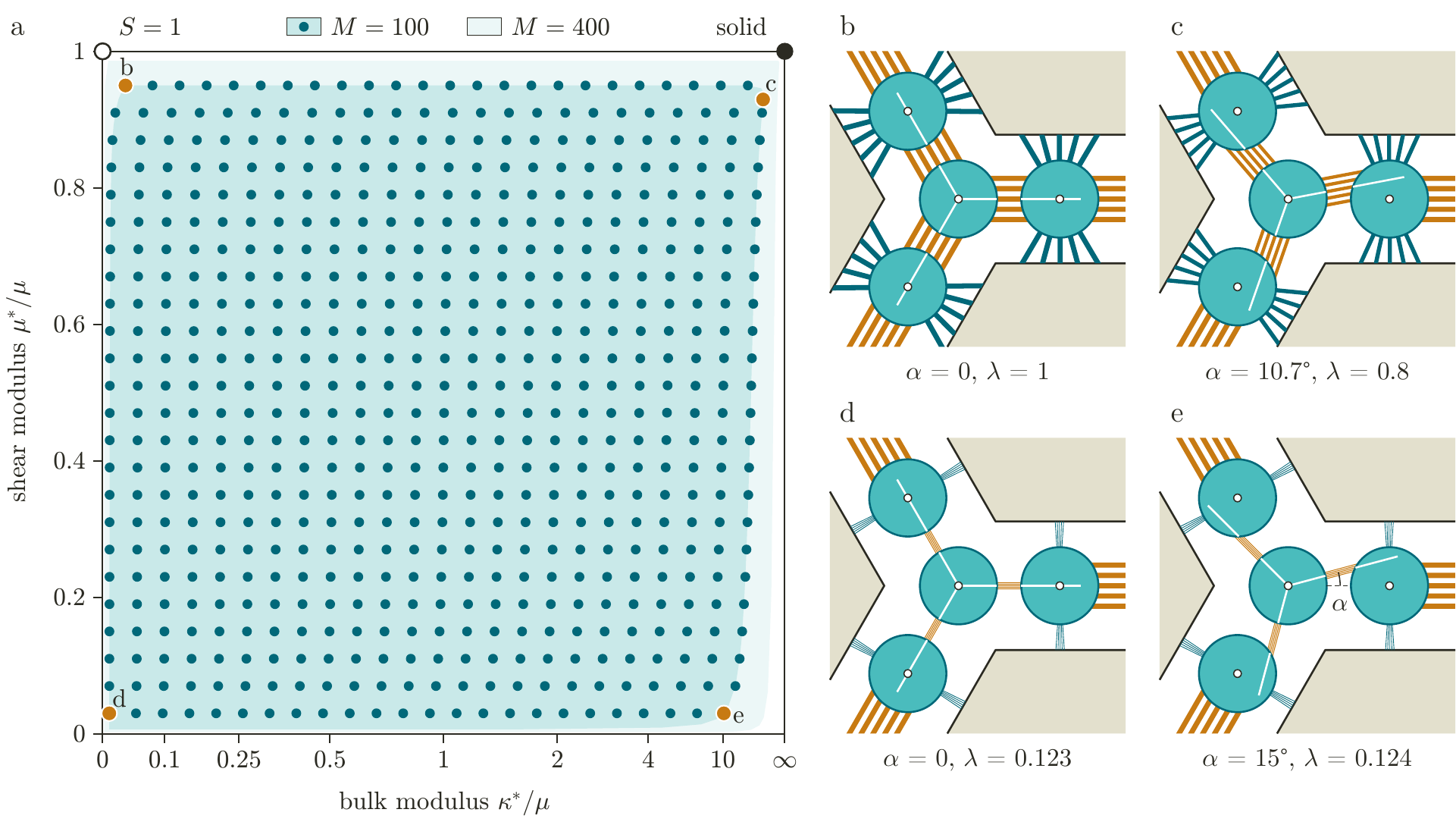}
  \caption{\textbf{One honeycomb with two design variables.} (a) Normalized moduli of 577 honeycombs with $M=100$ (dots), which differ only in the angle $\alpha$ of the bundles at the junctions and in the width factor $\lambda$. The darker area shows the computed range for $M=100$, and the lighter area shows that for $M=400$. The horizontal axis is linear in $\kappa^{*}/(\kappa^{*}+\mu)$, so it ends at $\kappa^{*}=\infty$. The black circle marks the full solid. (b--e) Three-block junctions of the honeycombs marked in (a). The white lines show the bundle directions at the junction. (b) The honeycomb in Section~\ref{sec:2.1}. As $M$ increases, its moduli approach the open circle, $S=1$. (c) Rotated bundles. The white lines now miss the centers of the neighboring disks. (d) Narrow fans and bundles. (e) Both changes, with the angle $\alpha$ indicated relative to the unrotated direction (dashed line). The drawings show only five of the $M^{2}$ plates in each fan and bundle. In (d) and (e), the bundles at the junction are drawn ten times wider than they are, so that their plates can be seen.}
  \label{fig:3}
\end{figure}

\textbf{The angle of the bundles.} In dilation, all disks rotate together unless the bundles hold them.
In the honeycomb (Section~\ref{sec:2.1}), the bundles cannot hold them because their plates are parallel to the lines between the pivots and only bend (Section~\ref{sec:2.2}).
We now rotate the three bundles at every junction by the same angle $\alpha$ about the center of the junction disk, counterclockwise as in Fig.~\ref{fig:3}c, e.
The disks can no longer rotate together without changing the length of the plates in these bundles at first order.
Each bundle holds the last disk on the face against rotation.
The bundles along the face hold the rest of the row, as they do in shear.
The gaps can now transmit a hydrostatic stress from block to block, so the honeycomb resists dilation.
At a larger angle, the same rotation stretches the plates more, so the bundles hold the disks more firmly, increasing the bulk modulus.

\textbf{The widths of the fans and bundles.} In shear, the bundles at the junction hold the disks with their moments, and the fans transmit both components of the traction, like glue (Section~\ref{sec:2.3}).
The plates are elastic, so a bundle does not hold a disk completely.
In a narrower bundle, the plates are thinner and closer to the center line, so the bundle is less stiff against rotation.
Thus, the disks rotate, and the gap opens or closes.
In a narrower fan, the plates are thinner and closer to the face normal, so they resist sliding less.
Thus, the blocks slide along the gap.
Both changes soften the glue, reducing the effective shear modulus.

One width factor $0<\lambda\le1$ describes both changes.
The plates of a fan make the angles $\lambda\beta(2j-1-n)/n$ with the face normal.
The center lines of the plates in a bundle at a junction are located at the signed distances $\lambda^{2}y_{j}$ from its center line.
Every fan and bundle keeps its $n=M^{2}$ plates, which become thinner by the same factors, $\lambda$ in the fans and $\lambda^{2}$ in the bundles at the junctions.
The blocks, disks, pivots, and bundles along the faces remain unchanged.
For $\alpha=0$ and $\lambda=1$, this is the honeycomb in Section~\ref{sec:2.1}.
The sixfold symmetry remains for every $\alpha$ and $\lambda$, so all these honeycombs are isotropic.

\textbf{Computed moduli.} Figure~\ref{fig:3}a shows the normalized moduli of 577 honeycombs with $M=100$ that differ only in $\alpha$ and $\lambda$.
We compute them as in Section~\ref{sec:2.4}, but only on the coarsest of the three meshes and without extrapolation.
At seven points of the chart, a finer mesh changes both moduli by less than 0.03\%.
The honeycomb in Section~\ref{sec:2.1} has $\kappa^{*}/\mu=0.035$ and $\mu^{*}/\mu=0.950$ (Fig.~\ref{fig:3}b).
Rotating the bundles by $\alpha=10.7^{\circ}$ raises $\kappa^{*}/\mu$ to 30.4, whereas $\mu^{*}/\mu$ remains high, at 0.929 (Fig.~\ref{fig:3}c).
The fans and these bundles are slightly narrower here ($\lambda=0.8$), which leaves room for this rotation.
Narrowing the fans and these bundles ($\alpha=0$, $\lambda=0.123$) reduces $\mu^{*}/\mu$ to 0.030, whereas $\kappa^{*}/\mu$ remains small, at 0.010 (Fig.~\ref{fig:3}d).
With a large angle and a small width factor ($\alpha=15^{\circ}$, $\lambda=0.124$), the honeycomb is stiff in dilation and soft in shear, with $\kappa^{*}/\mu=10.2$ and $\mu^{*}/\mu=0.030$ (Fig.~\ref{fig:3}e).
Other values yield different pairs.
For instance, $\kappa^{*}/\mu=1.000$ and $\mu^{*}/\mu=0.500$ are obtained with $\alpha=0.9882^{\circ}$ and $\lambda=0.293$.
At a given $\lambda$, the angle changes $\mu^{*}$ by less than 10\%, as expected for bundles that transmit only moments in shear.

For $M=100$, we vary $\lambda$ from 0.05 to 1 and $\alpha$ from 0 to $15^{\circ}$, subject to plate clearance.
In this range, $\kappa^{*}/\mu$ varies from 0.010 to 30.4 and $\mu^{*}/\mu$ from 0.006 to 0.950 (darker area in Fig.~\ref{fig:3}a).
Where $\mu^{*}$ is small, the area ends at a smaller $\kappa^{*}$, because the thinner plates of narrow fans and bundles also stretch more under a hydrostatic stress.
For $M=400$ and $\lambda$ down to 0.029, $\kappa^{*}/\mu$ varies from 0.002 to 124 and $\mu^{*}/\mu$ from 0.002 to 0.986 (lighter area).
The lighter area is drawn from 19 honeycombs on its edge.
Both moduli change continuously with $\alpha$ and $\lambda$.
With $M=100$, the honeycomb should therefore reach any pair in the darker area, not only the pairs marked by dots.
For $M=400$, the area is larger on all four sides.
We expect it to approach the whole square in Fig.~\ref{fig:3}a as $M$ increases.

The bulk modulus of the incompressible solid is infinite, so $\kappa^{*}$ can only be compared with $\mu$.
For a compressible solid with bulk modulus $\kappa$ and shear modulus $\mu$, the compliance transformation in Section~\ref{sec:2.4} \citep{Cherkaev1992} yields the moduli without a new FEA.
For a given mean stress, it leaves the stresses unchanged, adds $1/\kappa$ to the bulk compliance, and subtracts $1/\kappa$ from the shear compliance, both of the solid and of the honeycomb.
To arrive at $\kappa$ and $\mu$, we start from the honeycomb made of an incompressible solid with a smaller shear modulus $\mu_{0}$, where $1/\mu_{0}=1/\mu+1/\kappa$.
Its moduli are those in Fig.~\ref{fig:3}a, with $\mu_{0}$ in place of $\mu$.
For $\kappa=2\mu$, $\mu_{0}=2\mu/3$, and the honeycomb in Fig.~\ref{fig:3}c has $\kappa^{*}/\kappa=0.91$ and $\mu^{*}/\mu=0.90$.

\citet{Ostanin2018} computed a broad range of moduli for two families of structures with four parameters each.
\citet{Revier2025} rotated compliant elements in two hexagonal lattices and found, by FEA, all four combinations of high and low resistance to dilation and shear.
For the incompressible solid, Bogdan reported that every pair can be reached, including those with $\kappa^{*}=0$, with a cell constructed for each pair \citep{Bogdan2026,Bogdan2026b}.
Here, one arrangement with two design variables, $\alpha$ and $\lambda$, yields the computed range in Fig.~\ref{fig:3}a.

\section{Conclusions}\label{sec:conclusions}

We show that a honeycomb with rotating disks reaches $S=1$ in Milton's problem in the limit of many disks: its effective bulk modulus tends to zero, while its shear modulus approaches that of the solid.
The improvement over the honeycomb with sliding interfaces \citep{Chen2026} arises from the connection between the blocks.
In that construction, each interface transmits only one component of the traction in the limit of thin plates, so the blocks cannot carry a uniform shear stress.
With glued interfaces, that honeycomb would be the solid itself \citep{Chen2026}, but it could not expand freely.
In the present construction, the disks glue the blocks together in shear and release them in dilation.
When the disks rotate together, the gaps open, and the plates only bend.
When the disks are held against rotation, the gaps transmit both components, and the blocks carry a nearly uniform stress.
Only a small moment is left on each disk.
At the junctions, these moments cancel in shear but not under hydrostatic stress.
This difference separates the two moduli.

The disk at a junction also explains why the same arrangement can have different moduli.
Except for the small bending resistance of the plates, its three bundles transmit only forces through its center in dilation and only moments in shear.
When these bundles are rotated, their forces hold the disks along the faces against rotation, thus increasing the bulk modulus.
When the fans and these bundles are narrowed, the glue becomes softer, thus reducing the shear modulus.
With 100 disks on each face, FEA yields bulk moduli from $0.01\mu$ to $30\mu$ and shear moduli from $0.006\mu$ to $0.95\mu$, and with 400 disks, both ranges are wider.
All results are for linear elasticity and infinitesimal strains.
When the honeycomb in Section~\ref{sec:2.1} expands by the strain $e$, its disks rotate by $e/a$ radians (Section~\ref{sec:2.2}).
For $M=100$, this is 1 rad at a strain of only $3.3\times10^{-5}$, so the results hold only for much smaller strains.
We do not consider buckling of the thin plates.

\section*{Declaration of generative AI and AI-assisted\\ technologies in the manuscript preparation process}

During the preparation of this work, the author used Anthropic Claude, OpenAI GPT, and Google Gemini as research and writing tools.
The author led the research and conceived the final design.
Under the author's direction, the tools were used to explore candidate designs, to assist in deriving equations, to write numerical and plotting code, to draft vector schematics, and to prepare an initial draft of the text.
No generative AI image models were used to create or alter any figure.
After using these tools, the author verified all scientific, mathematical, and computational content, reviewed and edited the manuscript as needed, and takes full responsibility for the content of the published article.

\bibliographystyle{unsrtnat}
\bibliography{references}

\clearpage
\appendix
\makeatletter
\renewcommand{\@seccntformat}[1]{\csname pre#1\endcsname\csname the#1\endcsname\csname post#1\endcsname\quad}
\makeatother
\newcommand{\presection}{Appendix~}
\newcommand{\postsection}{.}
\newcommand{\presubsection}{}
\newcommand{\postsubsection}{}

\section{The trial stress in shear}\label{sec:B}

This appendix completes the trial stress analysis in Section~\ref{sec:2.3} and proves the lower bound in Result~\ref{res:2}.

\textbf{Objective.} The integral in \eqref{eq:13} covers the solid in one periodic cell, which consists of one block $\Omega$, disks, and plates.
The uniform stress $T$ in the block, with $|T|=1$, contributes the area of the block, $|\Omega|=\frac{\sqrt{3}}{2}(1-h)^{2}$, which is also the numerator of \eqref{eq:13}.
We show that all other stresses add at most $C'h$ to the integral,
\begin{equation}\label{eq:A.goal}
  \int|\dev\sigma|^{2}\,dX\le|\Omega|+C'h,
\end{equation}
where $C'$ does not depend on $M$.
Because $|\Omega|>0.7$ for $M\ge7$, \eqref{eq:13} yields $\mu^{*}/\mu\ge|\Omega|/(|\Omega|+C'h)\ge1-C'h/|\Omega|\ge1-C_{1}h$, where $C_{1}=C'/0.7$.
This is the lower bound in Result~\ref{res:2}.
In terms of energy, \eqref{eq:A.goal} means that the trial stress stores at most $1+C_{1}h$ times the energy of the full solid under the same mean stress, for any value of $\mu$.
It remains to prove \eqref{eq:A.goal}.
Below, $C$ denotes constants that do not depend on $M$ and may differ from line to line.

\textbf{Splitting the integral.} In the block, the trial stress is $\sigma=T+\sigma'$, where $\sigma'$ is the additional stress due to the gaps.
There, $|\dev\sigma|^{2}=|T|^{2}+2T:\sigma'+|\dev\sigma'|^{2}$, because $T$ is deviatoric.
For any stress, $|\dev\sigma|^{2}\le|\sigma|^{2}$, because $|\sigma|^{2}$ also includes the pressure.
The integral in \eqref{eq:A.goal} is at most
\begin{equation}\label{eq:A.split}
  |T|^{2}|\Omega|+\int_{\text{plates}}|\sigma|^{2}\,dX+\int_{\text{disks}}|\sigma|^{2}\,dX+\int_{\Omega}|\sigma'|^{2}\,dX+2\int_{\Omega}T:\sigma'\,dX.
\end{equation}
The first term is $|\Omega|$, because $|T|=1$.
The next three are the contributions of the plates, the disks, and the additional stress, and the last is a mixed term.
We show, in this order, that each of these four terms is at most $Ch$.
The plates and disks are in the gaps, which occupy an area of at most $\sqrt{3}h$ per cell.
They contribute at most $Ch$ to the integral if the average of $|\sigma|^{2}$ over them remains bounded as $h$ approaches zero.
In the block, the tractions of the plates have the same total force as the uniform stress $T$ on every pitch of length $h$.
We balance their difference mainly within an $h\times h$ square behind each pitch.
The $6M$ squares have a total area of order $h$, so they contribute at most $Ch$ to the integral.
The loads that remain near the vertices also add at most $Ch$, as shown below.

\textbf{Plates.} The stresses in the plates are known because each plate carries only an axial force.
We show that they do not grow with $M$.
In a fan, the plates share the force $\pm hT\hat{n}$ like equal springs that meet at the pivot.
The plate with the unit direction $\hat{d}_{j}$ carries the axial force $\hat{d}_{j}\cdot c$, where the vector $c$ satisfies $\sum_{j}(\hat{d}_{j}\cdot c)\,\hat{d}_{j}=\pm hT\hat{n}$.
Together, these springs have the stiffness $\sum_{j}\hat{d}_{j}\otimes\hat{d}_{j}$, whose smallest eigenvalue, along the gap, is
\begin{equation}\label{eq:A.fan}
  \frac{n}{2}-\frac{\sin2\beta}{2\sin(2\beta/n)}\ge\frac{n}{2}(1-\cos\beta)>\frac{n}{10}.
\end{equation}
It increases in proportion to $n$ because the plates spread over the same angles for every $M$.
By \eqref{eq:A.fan}, the axial forces are at most $10h/n$.
The plates have the width $t=h/(5n)$, so the axial stress is at most 50.
In a bundle with the moment $P_{i}$, the plate at the signed distance $y_{j}$ carries an axial force of magnitude $|P_{i}y_{j}|/\sum_{k}y_{k}^{2}$.
The forces are tensile on one side and compressive on the other, so that they have no resultant and form the moment $P_{i}$.
With $\sum_{k}y_{k}^{2}=\frac{nh^{2}}{75}(1-n^{-2})$ and $|P_{i}|\le0.3a$, the axial stress is at most $30a/h^{2}$, which is 30 for $a=h^{2}$.

A plate with the direction $\hat{d}$ and the axial force $F$ carries the constant stress $\frac{F}{t}\,\hat{d}\otimes\hat{d}$, so its long sides are traction-free.
At its ends, which may be curved or inclined, the traction is at most $|F|/t$, and its resultant is the force $F$ along the center line.
The stresses in all plates are bounded, and the plates occupy only a part of the gaps, so they contribute at most $Ch$.

\textbf{A body under a given load.} For the disks and the block, only the plate tractions are known.
Any stress that balances them is allowed in \eqref{eq:13}, and we need one with a small integral of $|\sigma|^{2}$.
Let $K$ be such a body or a part of it: a disk, a square, or a regular hexagon of size $\rho$.
A load $f$ (force per length) acts on its boundary or along given lines inside it.
The load may vary from point to point, but its total force and moment are zero.
On a loaded line, the stresses on the two sides balance the load together.
Then $K$ has a symmetric equilibrium stress $\sigma$ under this load such that
\begin{equation}\label{eq:A.load}
  \int_{K}|\sigma|^{2}\,dX\le C\rho\int|f|^{2}\,ds,
\end{equation}
where $dX$ is an element of area and $ds$ is an element of length along the boundary and the lines.
The constant $C$ is the same for every such load and every $\rho$; it depends only on the shape of $K$ and on the position of the lines relative to $K$.
If only a part of a line is loaded, $f$ is zero on the rest of it, and $C$ does not change.
In particular, a bounded load on the boundary of a body of size $h$ yields at most $Ch^{2}$.

To obtain \eqref{eq:A.load}, we solve an auxiliary linear-elasticity problem on $K$ with the load $f$ and $\sigma=2G_{0}\epsilon(u)$, where $u$ is the displacement and the stiffness $G_{0}$ is arbitrary.
It has a solution because $f$ is balanced.
Only the resulting stress is used; the auxiliary material law need not be that of the incompressible constituent.
The work of the load equals the integral of $\sigma:\epsilon(u)$.
A rigid motion $r$, that is, a translation and a rotation of the whole body, does not contribute to this work, because the load is balanced.
Therefore,
\begin{equation}\label{eq:A.work}
  \int f\cdot(u-r)\,ds=\int_{K}\sigma:\epsilon(u)\,dX=\frac{1}{2G_{0}}\int_{K}|\sigma|^{2}\,dX.
\end{equation}
If the strains in $K$ are small, the boundary and any interior loaded lines move only a little relative to a rigid motion.
By Korn's inequality \citep{Horgan1995} and the trace inequality, there is a rigid motion $r$ such that
\begin{equation}\label{eq:A.korn}
  \int|u-r|^{2}\,ds\le C\rho\int_{K}|\epsilon(u)|^{2}\,dX=\frac{C\rho}{4G_{0}^{2}}\int_{K}|\sigma|^{2}\,dX.
\end{equation}
By the Cauchy--Schwarz inequality, the square of the work in \eqref{eq:A.work} is at most $\int|f|^{2}ds$ times the left-hand side of \eqref{eq:A.korn}, which yields \eqref{eq:A.load}.
The stiffness $G_{0}$ cancels, because under a given load, a softer solid deforms more but carries the same stress.

\textbf{Disks.} The load on a disk consists of the tractions of its plates.
They are bounded because the plate ends do not overlap.
Their total force is zero, and by \eqref{eq:10} and \eqref{eq:11}, so is their total moment.
By \eqref{eq:A.load}, the disk has an equilibrium stress with $\int|\sigma|^{2}dX\le Ch^{2}$.
A periodic cell contains $3M+2$ disks, fewer than $2/h$, so together they add at most $Ch$.

\textbf{Additional stress in the block.} The uniform stress $T$ requires the uniform traction $T\hat{n}$ on a face, where $\hat{n}$ is now the outward normal of the face and $\hat{\tau}=J\hat{n}$.
The plates, however, exert concentrated tractions $q$.
The additional stress $\sigma'$ has to balance the difference, $f=q-T\hat{n}$.
We divide the face into $M$ pitches of length $h$, one for each fan.
On each pitch, $q$ and $T\hat{n}$ have the same total force $hT\hat{n}$.
The line of action of the fan's resultant force passes through the pivot \eqref{eq:2}, whereas the resultant of $T\hat{n}$ acts at the middle of the pitch.
The load $f$ is bounded and has no total force, but it has the moment
\begin{equation}\label{eq:A.moment}
  m=\frac{h}{2}(hG+aN),\qquad |m|\le h^{2},
\end{equation}
which is the same on all pitches of a face.
Because \eqref{eq:A.load} requires a load without a total moment, we balance $f$ in two steps.

First, the layer of the block behind a face carries these moments like a beam under a uniform moment per length, with constant shear force.
Consider the $h\times h$ square of the block behind a pitch.
We balance the moment of $f$ by the shear tractions $-\frac{m}{h^{2}}\hat{n}$ and $\frac{m}{h^{2}}\hat{n}$ on the two lateral sides of the square, at the start and at the end of the pitch in the direction of $\hat{\tau}$.
They are bounded and form the moment $-m$.
By \eqref{eq:A.load}, a stress in the square with $\int|\sigma|^{2}dX\le Ch^{2}$ balances $f$ and these shear tractions.
The shear tractions of neighboring squares cancel because $m$ is the same on all pitches of a face.
A block has $6M$ such squares, and only the two squares next to the same vertex overlap.
Each point lies in at most two squares, and together they contribute at most $Ch$.

Second, only the shear tractions at the two ends of each face remain.
They act on the six short diagonals of the block, which are normal to its faces, each on a length $h$ next to a vertex.
Those of one face have zero net force and form the moment $-Mm$.
By \eqref{eq:9}, the moments of the six faces add up to zero, so the remaining tractions are in equilibrium.
The position of these diagonals in the block is the same for every $M$, so \eqref{eq:A.load} applies to the whole block, with one $C$ for all $M$.
Its size is of order 1, but the loaded length is only of order $h$, so a stress with $\int_{\Omega}|\sigma|^{2}dX\le Ch$ cancels the remaining tractions.
The stresses of both steps together form $\sigma'$, so $\int_{\Omega}|\sigma'|^{2}dX\le Ch$.

\textbf{Mixed term.} The last term in \eqref{eq:A.split} is twice the work of $f$ on the displacement $TX$ of a uniform strain.
Since $f$ has no total force on a pitch, only the displacement relative to the middle of the pitch contributes, which is at most $h/2$.
This work is at most $Ch^{2}$ on each of the $6M$ pitches, and at most $Ch$ in total.

\textbf{Sum.} The first term in \eqref{eq:A.split} is $|\Omega|$, and each of the other four is at most $Ch$.
This proves \eqref{eq:A.goal} and the lower bound in Result~\ref{res:2}.

\end{document}